\documentclass[journal]{IEEEtran}
\IEEEoverridecommandlockouts
\usepackage{cite}
\usepackage{amsmath,amssymb,amsfonts}
\usepackage{algorithmic}
\usepackage{graphicx}
\usepackage{textcomp}
\usepackage{xcolor}
\usepackage{array}
\usepackage{stfloats}
\usepackage{orcidlink} \hypersetup{hidelinks} \usepackage{needspace}
\newcolumntype{L}[1]{>{\raggedright\arraybackslash}p{#1}}
\newcolumntype{C}[1]{>{\centering\arraybackslash}p{#1}}
\begin{document}
\title{Physics-Informed Neural Network for Temperature Estimation of Liquid Cooled Multi-Chip Packages}
\author{
    \IEEEauthorblockN{Hefei Xu}\orcidlink{0009-0002-5447-5151}
    , \IEEEauthorblockN{Zheng Liu}\orcidlink{0000-0003-4869-8893}
    \\
    \IEEEauthorblockA{\textit{Department of Industrial and Manufacturing Systems Engineering\\University of Michigan-Dearborn, Dearborn, USA}}\\
}
\maketitle

\begin{abstract}
The cost of high-fidelity computational fluid dynamics (CFD) simulations motivates temperature estimation with few training geometries. This study develops a quick temperature estimation method using physical priors and few training geometries for a 2,700 W multi-chip package with liquid cooling. A convolutional neural network (CNN) uses geometry encoding and coordinate queries, while a compact U-Net predicts complete fields. Each architecture is evaluated through a physics-informed neural network (PINN) and a data-driven model. Paired comparisons use nested subsets of different training geometries, with loss weights fixed after a common validation screen using 9 training geometries. The primary metric is mean absolute percentage error over the full field relative to CFD temperatures. With 3 training geometries, CNN-PINN and U-Net-PINN achieved mean test errors of 17.5\% and 26.5\%, compared with 18.7\% and 40.8\% for their data-driven counterparts. U-Net-PINN trained on 3 geometries also achieved lower error than U-Net-Data trained on 9 geometries, which attained 29.5\%. U-Net-PINN retained lower test error at all 4 evaluated sizes, with relative error reductions of 35.2\% and 17.9\% compared with U-Net-Data at 3 and 9 geometries, respectively. With 9 training geometries, CNN-Data achieved the lowest mean test error at 10.9\%. The results show that using physical priors can improve accuracy in temperature estimation for chips, especially with limited training data.
\end{abstract}


\section{Introduction}

Heterogeneous integration produces nonuniform power distributions and localized heat generation, increasing the importance of spatially resolved thermal analysis \cite{ref1}. The joint design of microfluidic cooling and electronics illustrates how the geometry of cooling can be integrated with electronic thermal management \cite{ref2}. For multi-chip packages with liquid cooling, predicting how the temperature field changes with channel geometry is therefore important for evaluating alternative layouts.

Computational fluid dynamics (CFD) simulations of conjugate heat transfer (CHT) resolve coolant convection and solid conduction, but repeated evaluations can be costly during geometry exploration \cite{ref3}. Convolutional neural network (CNN) surrogates address this computational burden by learning mappings from geometry to physical fields \cite{ref3}. CNNs with an encoder and decoder have predicted pressure, velocity, and temperature in cold plates with liquid cooling and variable geometry \cite{ref3}.
Within this class of models, U-Net uses skip connections to combine encoder and decoder features during the reconstruction of spatial outputs at high resolution \cite{ref4}. These representations can be learned from labeled fields without explicitly enforcing the governing equations. A dense temperature field provides many spatial samples while still representing only one channel layout. Few training layouts therefore offer limited geometric diversity for predicting unseen configurations.

Physics-informed neural networks (PINNs) provide a complementary approach by incorporating governing equations and boundary conditions into the training objective \cite{ref5}, \cite{ref6}. Approaches that adapt to geometry have extended CNNs trained with physical constraints to parameterized partial differential equations (PDEs) at steady state on irregular domains \cite{ref7}. Thermal applications include temperature estimation for layouts of heat sources and forward or inverse problems of heat conduction using physical residuals computed by finite differences \cite{ref8}, \cite{ref9}. However, their comparative benefit across architectures remains unclear for unseen cooling-channel layouts when heat sources are fixed and only a few training geometries are available.

Translating physical constraints into accurate predictions also requires balancing their contribution to the training objective. Imbalanced backpropagated gradients can hinder the optimization of composite PINN losses \cite{ref10}, motivating adaptive strategies to balance losses \cite{ref11}. Benchmarking across diverse PDEs further shows that performance depends on the problem and the training method \cite{ref12}. Evaluating physical priors therefore requires attention to loss weight selection alongside network architecture and availability of training data.

\begin{figure*}[!t]
\centering
\includegraphics[width=1\textwidth]{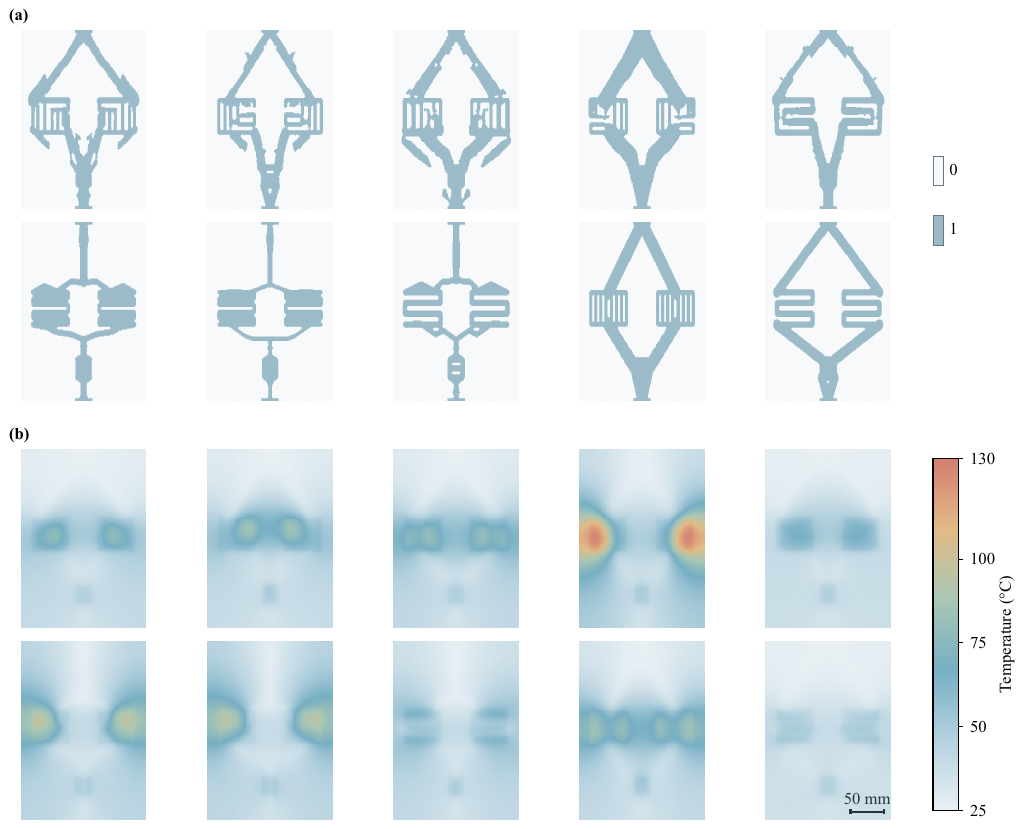}
\caption{(a) Ten selected cooling geometries and (b) their CFD reference temperature fields.}
\label{fig:overview}
\end{figure*}

This study compares CNN-PINN, CNN-Data, U-Net-PINN, and U-Net-Data for a package with liquid cooling containing 2 graphics processing units (GPUs) and 1 central processing unit (CPU). The package configuration and physical model build on our previous study \cite{ref13}. Paired comparisons use nested sets of 3, 5, 7, and 9 training geometries, with a common partition by geometry and matched initialization within each architecture. The weights for the data loss and boundary condition loss are selected through a screen using validation data and then held fixed across training set sizes. We empirically assess how efficiently these 4 complete predictors use training geometries. Mean percentage errors over the full field quantify trends with training size, while spatial comparisons with 3 training geometries locate the differences between predictors. Fig.~\ref{fig:overview} shows 10 selected channel geometries and their CFD fields.

\section{Physical Model and Dataset}

\subsection{Package Configuration}

The package configuration follows our previous study of a multi-chip package with liquid cooling \cite{ref13}. 2 graphics processing units (GPUs) and 1 central processing unit (CPU) lie beneath the cold plate. The planar domain measures 189.5 mm by 270.4 mm. Each GPU has a nominal 56.7 mm by 52.8 mm footprint and dissipates 1,200 W. The CPU occupies 22.8 mm by 30.6 mm and dissipates 300 W, giving a total heat load of 2,700 W.

The stack comprises a 4 mm copper layer and a 2 mm silicon device layer, with conductivities of 400 and 150 W m\textsuperscript{-1} K\textsuperscript{-1}, respectively. The source configuration uses water at 25 \textdegree{}C, a flow rate of 5 L min\textsuperscript{-1}, and a channel depth of 1 mm \cite{ref13}. Masks and temperature fields are represented on a 200 by 200 grid with values at cell centers. The corresponding spacings are 0.9475 mm and 1.352 mm in the two coordinate directions.

\subsection{Channel Masks and Reference Fields}

Each channel mask uses 1 for the fluid region and 0 elsewhere. The paired 200 by 200 reference fields originate from 13 cases of conjugate heat transfer simulated in OpenFOAM v13. Dataset metadata identifies the supplied arrays as junction temperature fields in \textdegree{}C. We denote these fields by $T_{\mathrm{CFD}}$ and retain their supplied values for supervision and evaluation. Fig.~\ref{fig:overview}(a) shows binary channel masks for 10 selected geometries from the original 13-case dataset, and Fig.~\ref{fig:overview}(b) shows the corresponding CFD reference temperature fields in \textdegree{}C. The 50 mm scale bar applies to all displayed geometries. Both groups show Designs 1, 2, 4, 5, 6, 9, 10, 11, 12, and 13, ordered from left to right and top to bottom.

The dataset spans branching layouts, parallel passages, and narrow peripheral flow paths. Fluid fractions range from 7.8\% to 28.8\%, and reference temperatures range from 25.10 \textdegree{}C to 126.50 \textdegree{}C. The maximum reference temperatures over the full field for Design 6 and Design 7 are 66.70 \textdegree{}C and 112.24 \textdegree{}C, respectively.
Uniform heat flux is assigned within each discretized chip footprint and normalized by its grid area. Integrating the source over the grid recovers the prescribed chip powers.
On the computational grid, each GPU footprint spans 60 by 39 cells, while the CPU footprint spans 24 by 23 cells.

\subsection{Data Partition by Geometry}

Complete geometries, rather than individual pixels, define the data partition. The 3 geometry training set comprises Designs 13, 5, and 8. Training sets of 5, 7, and 9 geometries successively add Designs 1 and 10, 4 and 11, and 2 and 12. Designs 3 and 9 form the validation set; Designs 6 and 7 form the test set. Validation fields rank the data and boundary condition loss weights. Test fields are evaluated after all 4 models complete training at each dataset size.

\section{Neural Network Models}

\subsection{CNN Geometry Encoder and Coordinate Query}

The geometry encoder uses 5 by 5, 3 by 3, and 3 by 3 convolutions with 8, 16, and 32 channels. Each convolution uses stride two, same padding, and a rectified linear activation. A 5 by 5 average pool with stride five retains a 5 by 5 spatial feature arrangement. A fully connected layer with a hyperbolic tangent activation produces a descriptor with 16 components. Concatenating this descriptor with two normalized coordinates gives the query vector with 18 components.

A multilayer perceptron maps each query to normalized temperature through four hidden layers of width 64 with hyperbolic tangent activations. Temperature is decoded using a 25 \textdegree{}C offset and a 50 \textdegree{}C temperature scale. For inference over the full field, one geometry descriptor is reused across all 40,000 cell centers, queried in blocks of up to 4,096 points.

\subsection{U-Net Field Estimation}

The compact U-Net uses an encoder and decoder connected by skip connections, following the original architecture \cite{ref4}. Two downsampling stages use 3 by 3 convolutions with 8 and 16 channels, rectified linear activations, and 2 by 2 average pooling. A convolution with 32 channels forms the bottleneck. Transposed 2 by 2 convolutions restore resolution, while skip connections concatenate features at matching scales. A final 1 by 1 convolution returns the normalized temperature field, decoded with the same offset and scale as the CNN.

Within each architecture, both formulations share the same network backbone. The PINN predictor outputs effective plate temperature $T_{\mathrm{p}}$ and applies the fixed correction across the thickness before comparison with CFD. The Data predictor outputs the reference temperature directly. Table~\ref{tab:predictors} summarizes the inputs, outputs, and supervision of the 4 complete predictors.

\begin{table*}[!t]
\caption{Inputs Outputs and Supervision of the 4 Predictors}
\label{tab:predictors}
\centering
\footnotesize
\setlength{\tabcolsep}{3pt}
\renewcommand{\arraystretch}{1.1}
\begin{tabular}{|L{.14\textwidth}|C{.11\textwidth}|C{.10\textwidth}|C{.15\textwidth}|C{.18\textwidth}|L{.22\textwidth}|}
\hline
\textbf{Predictor} & \textbf{Input} & \textbf{Network output} & \textbf{CFD comparison} & \textbf{Supervised pixels per case per update} & \textbf{Physical derivatives} \\ \hline
CNN-PINN & Mask and $x,y$ & $T_{\mathrm{p}}$ & $T_{\mathrm{p}}+q^{\prime\prime}R_{\mathrm{stack}}$ & 64 sampled & Automatic differentiation; 24 points per edge \\ \hline
CNN-Data & Mask and $x,y$ & $T_{\mathrm{CFD}}$ & Direct output & 64 matched & None \\ \hline
U-Net-PINN & Mask & $T_{\mathrm{p}}$ field & $T_{\mathrm{p}}+q^{\prime\prime}R_{\mathrm{stack}}$ & 40,000 & Grid finite differences and outer-edge gradients \\ \hline
U-Net-Data & Mask & $T_{\mathrm{CFD}}$ field & Direct output & 40,000 & None \\ \hline
\end{tabular}
\end{table*}

\subsection{Equivalent Thermal Equation}

The equivalent conduction model follows the formulation for the solid stack in \cite{ref13}. Preserving the combined lateral conductance of copper and silicon gives effective thermal conductivity, as shown in Eq. \eqref{eq:effective}.

\begin{equation}
\label{eq:effective}
{k}_{\mathrm{eff}}=\frac{{k}_{\mathrm{Cu}}{t}_{\mathrm{Cu}}+{k}_{\mathrm{Si}}{t}_{\mathrm{Si}}}{{t}_{\mathrm{eff}}}
\end{equation}
where $t_{\mathrm{eff}}$ = $t_{\mathrm{Cu}}$ + $t_{\mathrm{Si}}$ = 6 mm. The resulting $k_{\mathrm{eff}}$ is 316.6667 W m\textsuperscript{-1} K\textsuperscript{-1}, giving $k_{\mathrm{eff}}$ $t_{\mathrm{eff}}$ = 1.9 W K\textsuperscript{-1}. The steady planar heat balance is shown in Eq. \eqref{eq:balance}.

\begin{equation}
\label{eq:balance}
-{k}_{\mathrm{eff}}{t}_{\mathrm{eff}}\nabla ^{2}{T}_{\mathrm{p}}+ h({T}_{\mathrm{p}}-{T}_{\mathrm{f}}) = q^{\prime\prime}
\end{equation}
where $h(x,y)$, $T_{\mathrm{f}}(x,y)$, and $q^{\prime\prime}(x,y)$ denote the local heat transfer coefficient, coolant temperature, and prescribed heat flux, respectively. The auxiliary fields use the inherited canonical reduced-order model (ROM) with a fixed multiplier for heat transfer of 2.6841 \cite{ref13}. They provide physical supervision for training geometries. The 4 outer planar boundaries satisfy Eq. \eqref{eq:boundary}.

\begin{equation}
\label{eq:boundary}
\frac{\partial {T}_{\mathrm{p}}}{\partial n}=0
\end{equation}

The source model represents conduction across the thickness with the series resistance \cite{ref13}.

\begin{equation}
\label{eq:resistance}
{R}_{\mathrm{stack}}=\frac{{t}_{\mathrm{Si}}}{{k}_{\mathrm{Si}}}+\frac{{t}_{\mathrm{Cu}}}{{k}_{\mathrm{Cu}}}
\end{equation}

Eq.~\eqref{eq:resistance} gives $R_{\mathrm{stack}}$ = 2.3333\ensuremath{\times}10\textsuperscript{-5} m\textsuperscript{2} K W\textsuperscript{-1}. Equation~\eqref{eq:junction} gives the junction temperature predicted by the PINN.

\begin{equation}
\label{eq:junction}
{T}_{\mathrm{j}}={T}_{\mathrm{p}}+ q^{\prime\prime}{R}_{\mathrm{stack}}
\end{equation}

The Data prediction is the decoded network output, without the correction for thermal resistance. Inference requires a mask and, for the CNN, query coordinates; PINN predictions also use the fixed source correction. The $h$ and $T_{\mathrm{f}}$ fields for individual cases are unnecessary for validation or test inference.
Local channel heat transfer coefficients are extended through the prescribed field describing cooling contact. Coolant temperatures are updated through 4 coupled iterations of the heat balance. Reconstructing the fields with the archived canonical generator reproduced all nine training $h$ and $T_{\mathrm{f}}$ pairs exactly. The inherited ROM calibration remains fixed throughout the neural experiments.
The archived screening loader reads physical maps for all 13 layouts, although only maps for training layouts enter the physical losses. The loader used in the final comparison requires maps only for the training geometries. The geometry split applies to neural fitting and selection of loss weights.

\subsection{Normalized Training Objectives}

Spatial coordinates are mapped to [\ensuremath{-}1,1], and data residuals are normalized by $ {S}_{T}=50 {}^{\circ}\mathrm{C}$. The partial differential equation (PDE) residual $ {r}_{p}$ is the left side of Eq.~\eqref{eq:balance} minus $q^{\prime\prime}$. Its normalization scale is $Q=\max|q^{\prime\prime}|$. Boundary gradients are normalized by $ {S}_{b}=\frac{50}{\min\left({L}_{x},{L}_{y}\right)}$. The component losses are shown in Eq. \eqref{eq:data}\eqref{eq:physics}\eqref{eq:bc}.

\begin{equation}
\label{eq:data}
{L}_{d}=\operatorname{mean}\left[{\left(\frac{{T}_{\mathrm{pred}}-{T}_{\mathrm{CFD}}}{{S}_{T}}\right)}^{2}\right]
\end{equation}

\begin{equation}
\label{eq:physics}
{L}_{p}=\operatorname{mean}\left[{\left(\frac{{r}_{p}}{Q}\right)}^{2}\right]
\end{equation}

\begin{equation}
\label{eq:bc}
{L}_{b}=\operatorname{mean}\left[{\left(\frac{1}{{S}_{b}}\frac{\partial {T}_{\mathrm{p}}}{\partial n}\right)}^{2}\right]
\end{equation}

\Needspace*{6\baselineskip} These normalized components form the weighted PINN training objective, as shown in Eq. \eqref{eq:total}.

\begin{equation}
\label{eq:total}
{L}_{\mathrm{PINN}}={\lambda }_{d}{L}_{d}+{\lambda }_{p}{L}_{p}+{\lambda }_{b}{L}_{b}
\end{equation}

The Data models use $ {L}_{d}$ with unit weight. The CNN computes second derivatives by automatic differentiation, including the factors $ {\left(\frac{2}{{L}_{x}}\right)}^{2}$ and $ {\left(\frac{2}{{L}_{y}}\right)}^{2}$ from the chain rule. The U-Net uses central differences of second order on the interior 198 by 198 grid. Its boundary loss averages squared gradients from first differences over the 4 outer edges. Thermal residuals computed using finite differences also underlie the methods in \cite{ref8} and \cite{ref9}.

\section{Experimental Procedure}

\subsection{Screening of Loss Weights}

CNN-PINN and U-Net-PINN are screened separately with $\lambda _{\mathrm{p}}$=1. The initial grid combines $\lambda _{\mathrm{d}}$ in \{1,5,10\} with $\lambda _{\mathrm{b}}$ in \{0.1,0.5,1,2,5,7,10\}, yielding 21 configurations per architecture. Two further candidates retain the best initial data weight and multiply its boundary weight by 0.75 and 1.25. Every candidate receives 3,000 updates using Adam \cite{ref14}. Selection minimizes the mean validation error over the full field across Design 3 and Design 9 at that final update. All 23 configurations therefore share the same update budget and ranking criterion.

\begin{figure*}[!t]
\centering
\includegraphics{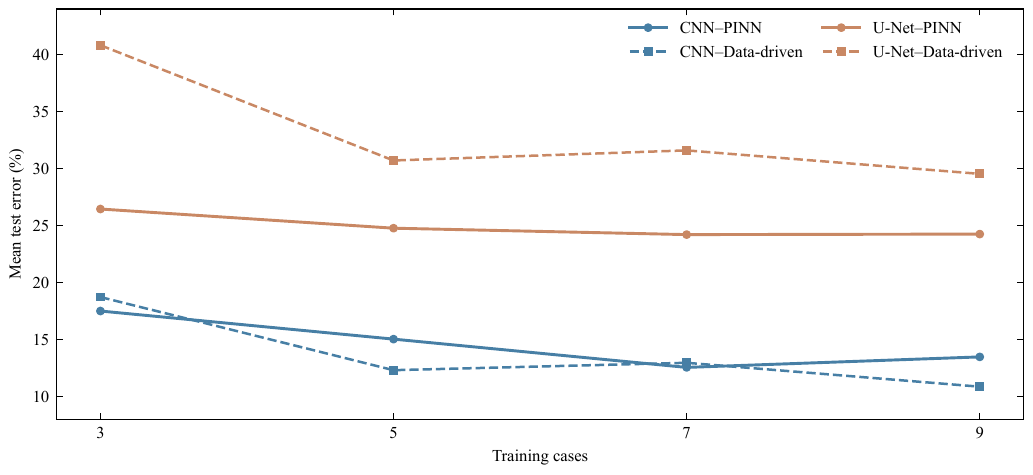}
\caption{Mean test error versus number of training geometries through different methods.}
\label{fig:trends}
\end{figure*}

\subsection{Paired Training and Dataset Size}

Each final predictor is trained for 3,000 Adam updates with a learning rate of 0.001. The initialization seed is 1701, and archived model configurations disable GPU execution. Each update samples 2 distinct training geometries. For each geometry, CNN-PINN samples 64 supervised pixels, 64 PDE pixels, and 24 points per outer boundary. Pixel sampling permits replacement. U-Net-PINN evaluates the complete supervised field and physical residuals computed on the grid.
Each Data baseline shares the initialization of the corresponding PINN and replays the same sequence of geometry batches. CNN-Data also reuses the supervised pixel indices. The nested training sets are defined in Section II.C. All sizes share the validation and test geometries. The PINN models use the weights selected with 9 training geometries at every evaluated size.

\Needspace*{8\baselineskip} \subsection{Error Evaluation over the Full Field}

For geometry $c$, the mean absolute percentage error over all $N=40{,}000$ pixels is defined by Eq. \eqref{eq:metric}.

\begin{equation}
\label{eq:metric}
{E}_{c}=\frac{100}{N}\sum_{i=1}^{N} \frac{|{T}_{\mathrm{pred},c,i}-{T}_{\mathrm{CFD},c,i}|}{|{T}_{\mathrm{CFD},c,i}|}
\end{equation}

The denominator uses the CFD temperature expressed in \textdegree{}C. Pixels receive equal weight within each field. Validation and test means each average their 2 case errors with equal case weights. Additional diagnostics report mean absolute error (MAE) over the full field in \textdegree{}C and absolute differences between predicted and reference maximum temperatures within the footprints. GPU maxima use the union of both GPU footprints; CPU maxima use the CPU footprint. These diagnostics use exact numeric matrices saved with the final prediction figures and checked against the archived reference arrays.
Validation is evaluated after the first update and every 25 updates thereafter. Reported prediction errors use the model after update 3,000. The lowest observed validation error and its update index describe training evolution. Reported times represent single training loops, including periodic validation over the full field.

\begin{figure*}[!t]
\centering
\includegraphics[trim=0 5bp 0 3bp,clip]{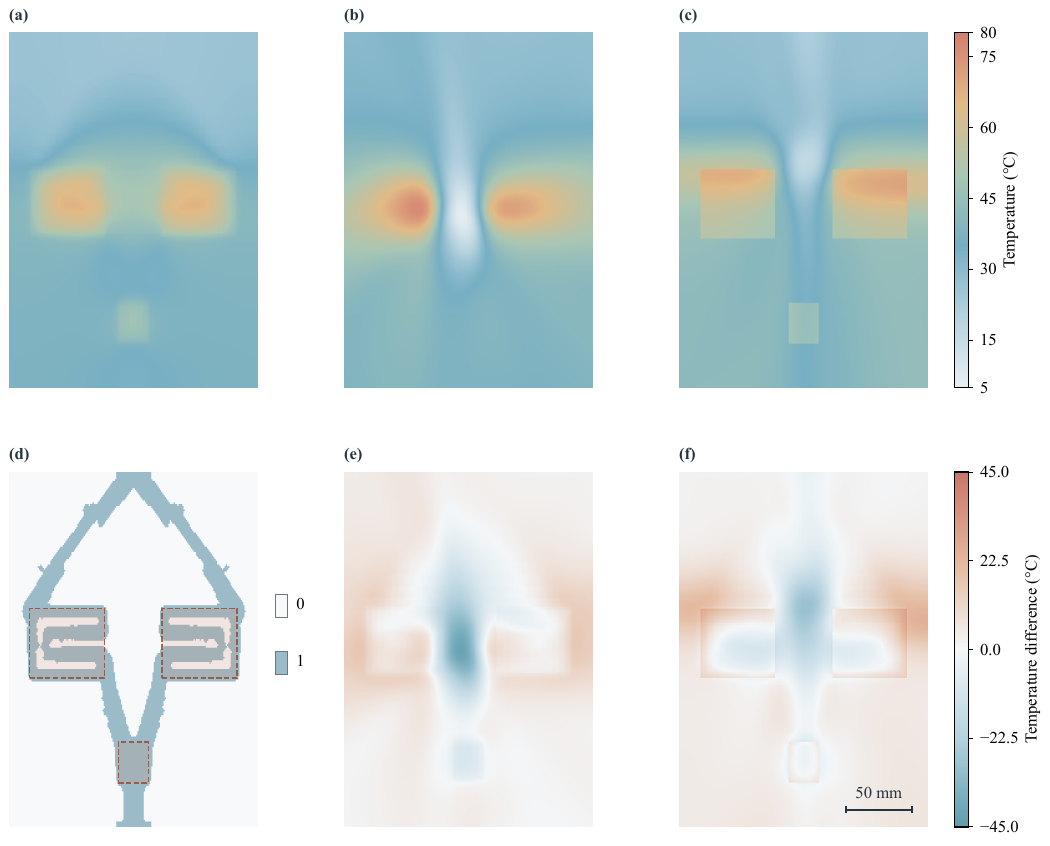}
\caption{Comparison on Design 6 with 3 training data, (a) CFD, (b) CNN-Data, (c) CNN-PINN, (d) channel geometry, (e) error of CNN-Data, (f) error of CNN-PINN.}
\label{fig:cnn}
\end{figure*}

\begin{figure*}[!t]
\centering
\includegraphics[trim=0 5bp 0 3bp,clip]{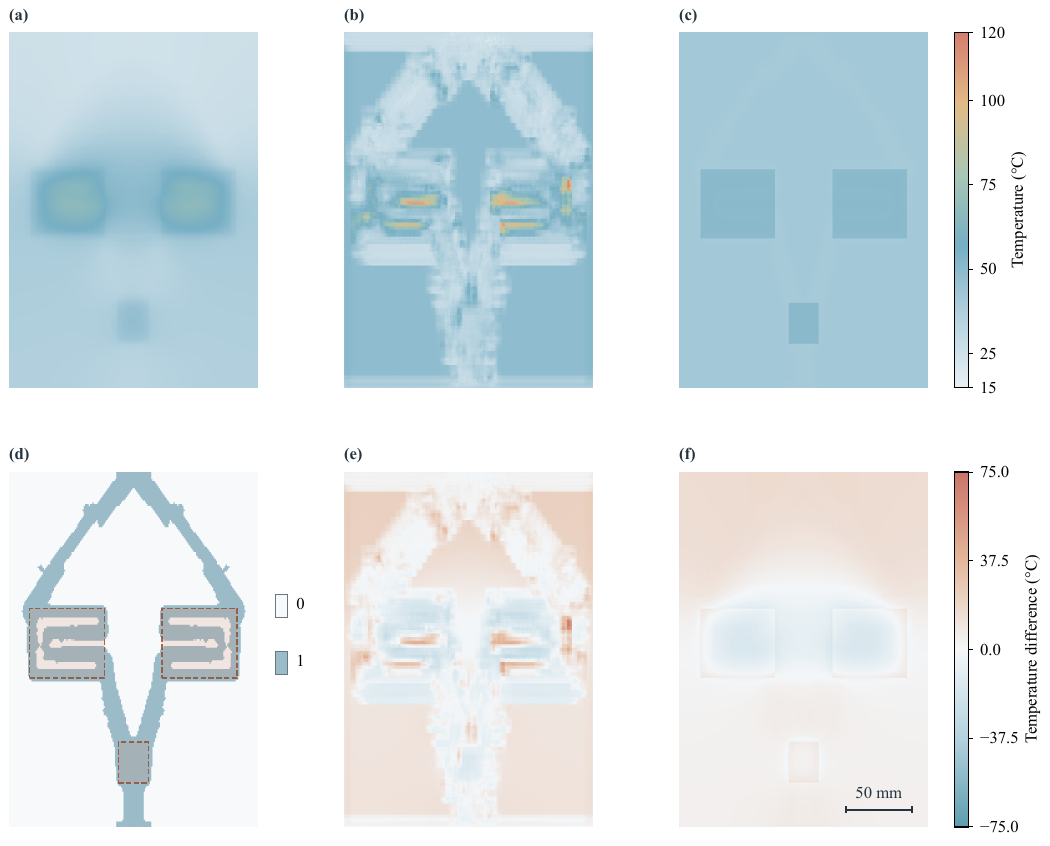}
\caption{Comparison on Design 6 with 3 training data, (a) CFD, (b) U-Net-Data, (c) U-Net-PINN, (d) channel geometry, (e) error of U-Net-Data, (f) error of U-Net-PINN.}
\label{fig:unet}
\end{figure*}

\section{Results and Discussion}

\subsection{Selected Loss Weights}

Screening selected [$\lambda _{\mathrm{d}}$,$\lambda _{\mathrm{p}}$,$\lambda _{\mathrm{b}}$]=[10,1,2] for CNN-PINN and [10,1,0.075] for U-Net-PINN. Their final validation means were 9.8\% and 20.4\%, respectively. The comparison with 9 training geometries reproduced both validation values. CNN-PINN achieved its lowest error among the 23 candidates with data weight 10 and boundary weight 2. Boundary weights 1.5 and 2.5 yielded 10.9\% and 10.1\%, respectively. For U-Net-PINN, reducing the initial best boundary weight from 0.1 to 0.075 lowered validation error from 20.5\% to 20.4\%. Both architectures selected data weight 10, with different boundary weights. These fixed weights were selected empirically, rather than through adaptive reweighting methods such as ReLoBRaLo \cite{ref11}.

\subsection{Data Efficiency Across Training Geometry Counts}

Fig.~\ref{fig:trends} compares mean test errors as the number of training geometries increases. Each point averages Designs 6 and 7 after 3,000 updates. Solid lines with circles denote PINN, and dashed lines with squares denote Data; blue denotes CNN and coral denotes U-Net. With 3 geometries, both PINN models achieved lower test errors than the corresponding Data models with the same architecture, with relative reductions of 6.5\% for CNN and 35.2\% for U-Net. U-Net-PINN retained lower mean test error at every evaluated training size. Its relative error reduction compared with U-Net-Data decreased from 35.2\% with 3 geometries to 17.9\% with 9 geometries.

U-Net-PINN trained on 3 geometries achieved 26.5\% mean test error, below the 29.5\% attained by U-Net-Data trained on 9 geometries. This corresponds to a 10.4\% relative error reduction under the common protocol for selecting weights. This result shows that U-Net-PINN can achieve lower mean test error with fewer geometries for neural fitting than U-Net-Data.
For CNN, PINN achieved lower mean error with 3 and 7 training geometries, while Data achieved lower error with 5 and 9 geometries. CNN-Data attained the lowest error with 9 training geometries among all 4 predictors, at 10.9\%. The benefit of physical information therefore depended on architecture and the evaluated training subset.

\subsection{Estimation with 3 Training Geometries}

Table~\ref{tab:three} summarizes the two test geometries after training on Designs 13, 5, and 8. Fig.~\ref{fig:cnn} presents the CNN predictions for Design 6 (G1016). Fig.~\ref{fig:unet} presents the U-Net predictions for the same test geometry. The differences are prediction minus CFD, so warm colors indicate overprediction and blue indicates underprediction. Temperatures and signed differences are in \textdegree{}C. Dashed lines outline the shaded GPU and CPU footprints; the 50 mm scale bar applies to all subfigures.

\begin{table}[h]
\caption{Full Field Test Errors with 3 Training Geometries}
\label{tab:three}
\centering
\footnotesize
\setlength{\tabcolsep}{3pt}
\renewcommand{\arraystretch}{1.1}
\begin{tabular}{|L{.32\columnwidth}|C{.20\columnwidth}|C{.20\columnwidth}|C{.16\columnwidth}|}
\hline
\textbf{Model} & \textbf{Design 6 (\%)} & \textbf{Design 7 (\%)} & \textbf{Mean (\%)} \\ \hline
CNN-PINN & 14.9 & 20.1 & 17.5 \\ \hline
CNN-Data & 15.0 & 22.5 & 18.7 \\ \hline
U-Net-PINN & 23.3 & 29.6 & 26.5 \\ \hline
U-Net-Data & 26.6 & 55.1 & 40.8 \\ \hline
\end{tabular}
\end{table}

Fig.~\ref{fig:cnn}(a) shows the two GPU heating regions and the smaller CPU region in the CFD reference. The CNN-Data field in Fig.~\ref{fig:cnn}(b) reproduces the two broad warm regions with smooth contours. The CNN-PINN field in Fig.~\ref{fig:cnn}(c) retains more distinct rectangular chip footprints. Their positions are identified by the channel mask and shaded outlines in Fig.~\ref{fig:cnn}(d).
Fig.~\ref{fig:cnn}(e) shows CNN-Data minus CFD, while Fig.~\ref{fig:cnn}(f) shows CNN-PINN minus CFD. The negative deviation between the GPU footprints is weaker for CNN-PINN, and the CPU region is closer to zero. Positive PINN deviations occur along the upper sides of the GPU footprints. The full field percentage errors remain close, at 14.9\% for CNN-PINN and 15.0\% for CNN-Data (Table~\ref{tab:three}). The similar scores therefore correspond to different spatial distributions of temperature error.

Fig.~\ref{fig:unet}(a) provides the same CFD reference for the U-Net comparison. The U-Net-Data prediction in Fig.~\ref{fig:unet}(b) contains localized warm streaks. The U-Net-PINN prediction in Fig.~\ref{fig:unet}(c) has a smoother surrounding field and distinct chip footprints. The mask in Fig.~\ref{fig:unet}(d) locates these features relative to the channel geometry. Fig.~\ref{fig:unet}(e) shows U-Net-Data minus CFD, with localized positive deviations along several channel branches. Fig.~\ref{fig:unet}(f) shows U-Net-PINN minus CFD, with weaker localized extrema, a smooth positive background and negative deviations within the GPU footprints. The full field percentage error decreases from 26.6\% for U-Net-Data to 23.3\% for U-Net-PINN (Table~\ref{tab:three}). On Design 6, the reduction in average percentage error is clearer for U-Net than for CNN.

\subsection{Estimation with 9 Training Geometries}

With 9 training geometries, CNN-Data achieved the lowest mean test error, 10.9\%, compared with 13.5\% for CNN-PINN (Table~\ref{tab:nine}). U-Net-PINN retained an advantage over U-Net-Data, reducing mean error from 29.5\% to 24.3\%. This corresponds to a 17.9\% relative error reduction.

\begin{table}[h]
\caption{Final Performance with 9 Training Geometries}
\label{tab:nine}
\centering
\footnotesize
\setlength{\tabcolsep}{3pt}
\renewcommand{\arraystretch}{1.1}
\begin{tabular}{|L{.32\columnwidth}|C{.20\columnwidth}|C{.20\columnwidth}|C{.16\columnwidth}|}
\hline
\textbf{Model} & \textbf{Val. (\%)} & \textbf{Test (\%)} & \textbf{Train (s)} \\ \hline
CNN-PINN & 9.8 & 13.5 & 195.22 \\ \hline
CNN-Data & 8.7 & 10.9 & 73.54 \\ \hline
U-Net-PINN & 20.4 & 24.3 & 158.48 \\ \hline
U-Net-Data & 18.6 & 29.5 & 135.69 \\ \hline
\end{tabular}
\end{table}

Table~\ref{tab:cases} reports the errors for each test geometry. CNN-PINN had lower error on Design 6, whereas CNN-Data had lower error on Design 7. U-Net-PINN reduced errors on both geometries, by 18.7\% and 17.3\% relative to U-Net-Data, respectively. Thus, the U-Net advantage persisted with 9 training geometries, while the CNN ordering depended on the test layout.

\begin{figure*}[!t]
\centering
\includegraphics[trim=0 3bp 0 7bp,clip]{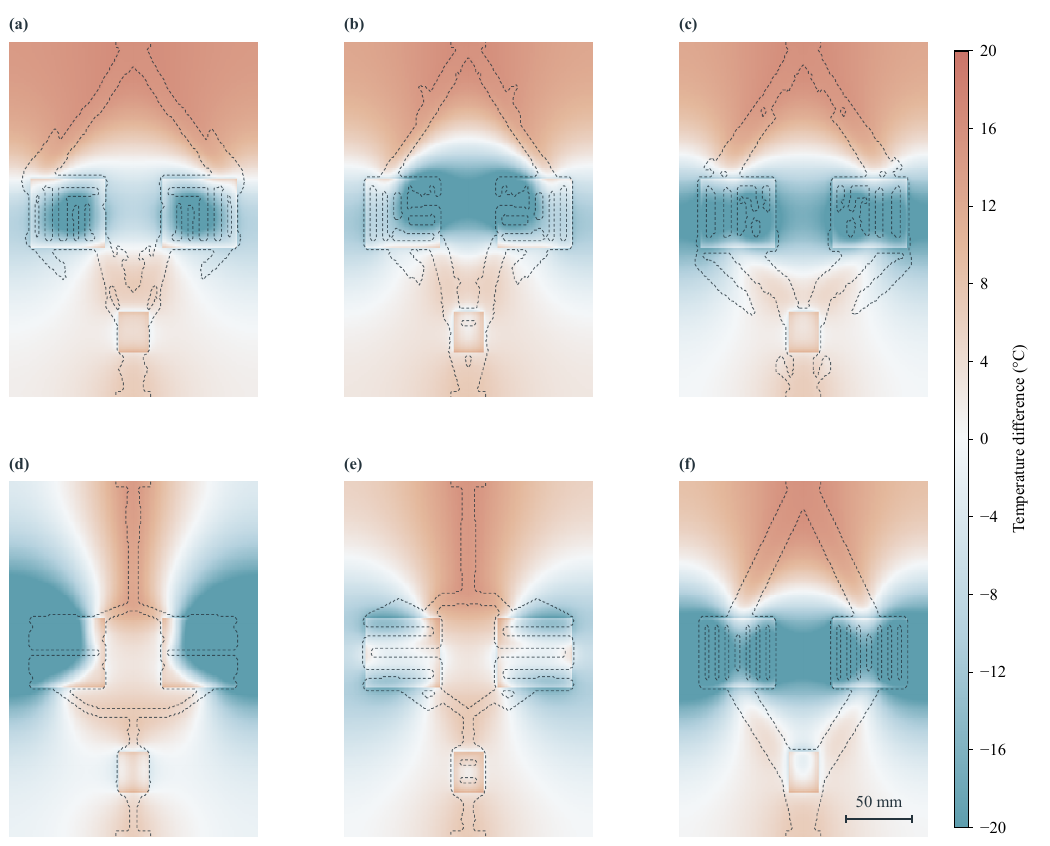}
\caption{U-Net-PINN temperature differences with 3 training data, (a) Design 1, (b) Design 2, (c) Design 4, (d) Design 10, (e) Design 11, and (f) Design 12.}
\label{fig:unet-six}
\end{figure*}

\begin{table}[h]
\caption{Errors over the Full Field for the 2 Test Geometries}
\label{tab:cases}
\centering
\footnotesize
\setlength{\tabcolsep}{3pt}
\renewcommand{\arraystretch}{1.1}
\begin{tabular}{|L{.32\columnwidth}|C{.28\columnwidth}|C{.28\columnwidth}|}
\hline
\textbf{Model} & \textbf{Design 6 (\%)} & \textbf{Design 7 (\%)} \\ \hline
CNN-PINN & 6.8 & 20.2 \\ \hline
CNN-Data & 8.6 & 13.2 \\ \hline
U-Net-PINN & 18.9 & 29.6 \\ \hline
U-Net-Data & 23.3 & 35.8 \\ \hline
\end{tabular}
\end{table}

\subsection{Absolute Temperature Diagnostics}

Table~\ref{tab:diagnostics} reports absolute errors derived from the stored final predictions. On Design 6, CNN-PINN reduced the peak error within the GPU footprints to 3.24 \textdegree{}C, compared with 6.88 \textdegree{}C for CNN-Data. On Design 7, CNN-Data gave the lower error in the peak GPU temperature, 15.06 \textdegree{}C compared with 24.69 \textdegree{}C.

\begin{table}[!t]
\caption{Absolute Temperature Errors with 9 Training Geometries}
\label{tab:diagnostics}
\centering
\footnotesize
\setlength{\tabcolsep}{2.5pt}
\renewcommand{\arraystretch}{1.1}
\begin{tabular}{|L{.28\columnwidth}|C{.12\columnwidth}|C{.14\columnwidth}|C{.17\columnwidth}|C{.17\columnwidth}|}
\hline
\textbf{Model} & \textbf{Design} & \textbf{MAE (\textdegree{}C)} & \textbf{GPU peak error (\textdegree{}C)} & \textbf{CPU peak error (\textdegree{}C)} \\ \hline
CNN-PINN & 6 & 2.64 & 3.24 & 1.60 \\ \hline
CNN-Data & 6 & 3.13 & 6.88 & 8.11 \\ \hline
U-Net-PINN & 6 & 6.27 & 17.74 & 1.41 \\ \hline
U-Net-Data & 6 & 7.96 & 27.67 & 4.57 \\ \hline
CNN-PINN & 7 & 13.14 & 24.69 & 35.74 \\ \hline
CNN-Data & 7 & 8.60 & 15.06 & 40.53 \\ \hline
U-Net-PINN & 7 & 19.81 & 63.46 & 45.57 \\ \hline
U-Net-Data & 7 & 20.70 & 36.36 & 49.65 \\ \hline
\end{tabular}
\end{table}

U-Net-PINN lowered MAE over the full field on both test cases. Its error in the peak GPU temperature on Design 7 was 63.46 \textdegree{}C, compared with 36.36 \textdegree{}C for U-Net-Data. The MAE over the full field and errors in footprint maxima therefore describe different aspects of prediction agreement.

\subsection{Computational Cost and Comparison Protocol}

Table~\ref{tab:nine} also reports training times with 9 geometries. CNN-PINN and CNN-Data required 195.22 s and 73.54 s, respectively; corresponding U-Net times were 158.48 s and 135.69 s. These single-loop measurements include periodic validation. Experiments used a MicroElectronics G445 desktop with an Intel Core i9-12900K CPU (16 cores, 24 threads) and 32 GB RAM. The system ran Windows 11 Pro and included an NVIDIA GeForce RTX 4070 GPU; training used the CPU with GPU execution disabled. CNN-PINN uses automatic differentiation, whereas U-Net-PINN computes physical residuals on the grid.
The comparison evaluates complete predictors under the same update budget and geometry partition. PINN combines the fixed thermal correction with PDE and boundary losses. Table~\ref{tab:predictors} identifies differences in supervision and physical derivatives. All reported values use seed 1701, with loss weights inherited from the screen using 9 training geometries.

\subsection{Spatial Distribution of U-Net-PINN Errors}

We trained U-Net-PINN on 3 channel designs and applied it to 6 additional designs. Fig.~\ref{fig:unet-six} shows the difference between the predicted and CFD temperatures for each design. Dashed lines mark the channel boundaries.

\Needspace*{7\baselineskip} In 5 of the 6 designs in Fig.~\ref{fig:unet-six}, U-Net-PINN overpredicted temperatures across most of the upper half of the domain. In Fig.~\ref{fig:unet-six}(d), the overprediction was concentrated near the top center. The model generally underestimated temperatures within both GPU footprints. In all 6 designs, the MAE was lower in the bottom half, averaging 5.1~\textdegree{}C versus 11.5~\textdegree{}C in the top half.

Despite these local deviations, the full field percentage error averaged 19.7\% across the 6 designs (14.8\% to 22.1\%), with an MAE of 8.3~\textdegree{}C. The mean across all 7 designs shown, including Design 6 (23.3\%), was 20.2\%. With only 3 training designs, U-Net-PINN achieved the largest relative gain over its data-driven counterpart, a 35.2\% reduction in mean test error (Table~\ref{tab:three}).

\section{Conclusion}

This study assessed the value of physical priors for temperature estimation when neural fitting uses limited training data. Four complete predictors were compared for a 2,700 W multi-chip package with liquid cooling using paired training and nested geometry subsets. With 3 training geometries, CNN-PINN and U-Net-PINN reduced mean test error by 6.5\% and 35.2\% relative to the corresponding Data models.
The strongest result concerning data efficiency occurred within U-Net under the common screening protocol. U-Net-PINN with 3 training geometries achieved 26.5\% mean test error, below the 29.5\% of U-Net-Data with 9 geometries. U-Net-PINN retained lower test error at all 4 evaluated sizes, although its advantage was smaller with 9 training geometries than with 3. CNN-Data achieved the lowest mean error with 9 training geometries, at 10.9\%, while the CNN ordering varied across training subsets.
For the evaluated split and fixed screening protocol, physical priors improved the use of limited geometry labels, most clearly within U-Net. These findings support selecting temperature predictors according to the available training geometries and network architecture with limited data. Errors over the full field and peak diagnostics within chip footprints provide complementary measures of temperature estimation accuracy.

\IEEEtriggeratref{8}
\bibliographystyle{IEEEtran} \bibliography{references}

\end{document}